\documentclass[aps,pre,twocolumn,superscriptaddress,longbibliography,floatfix]{revtex4-2}

\usepackage[T1]{fontenc}
\usepackage[utf8]{inputenc}
\usepackage{amsmath,amssymb,bm}
\usepackage{graphicx}
\graphicspath{{./figs/}}
\usepackage{xcolor}
\usepackage[colorlinks=true,linkcolor=blue,citecolor=blue,urlcolor=blue]{hyperref}
\usepackage[nameinlink,capitalise,noabbrev]{cleveref}
\crefname{figure}{Fig.}{Figs.}
\Crefname{figure}{Figure}{Figures}
\crefname{equation}{Eq.}{Eqs.}
\Crefname{equation}{Equation}{Equations}
\crefname{paragraph}{paragraph}{paragraphs}
\Crefname{paragraph}{Paragraph}{Paragraphs}
\newcommand{\TP}[1]{\textcolor{magenta}{#1}}
\usepackage{comment}

\begin{document}
\date{\today}
\title{Synchronization with a Shabbat elevator}

\author{Sakurako Tanida}
\email{u-tanida@g.ecc.u-tokyo.ac.jp}
\affiliation{Department of Aeronautics and Astronautics, Graduate School of Engineering, The University of Tokyo, Tokyo, Japan}

\author{Mitsusuke Tarama}
\affiliation{Department of Physics, Kyushu University, Fukuoka, Japan}

\author{Thorsten P\"oschel}
\affiliation{Institute for Multiscale Simulation, Friedrich-Alexander-Universit\"at Erlangen-N\"urnberg, Germany}

\begin{abstract}
Most elevators operate on demand, whereas a Shabbat elevator follows a fixed schedule, stopping at every floor independently of passenger requests. Using numerical simulations, we investigate the collective dynamics of a system combining a Shabbat elevator and an on-demand elevator. In the downward scenario, passenger waiting time exhibits a non-monotonic dependence on the Shabbat elevator’s dwell time. As the dwell time increases beyond the synchronized regime, the two elevators lose synchronization and become more evenly distributed, reducing passenger waiting times despite the longer stops. Approximate catch-up criteria estimate the boundaries of the synchronized regime in the downward scenario. In the upward scenario, the run-averaged order parameter shows no clear peak, although windowed measurements reveal intervals of high departure regularity. Performance improvements are confined to a limited parameter range. These results show how passenger-mediated synchronization can affect transport performance in systems combining Shabbat and on-demand operation.

\end{abstract}
\maketitle

\section{Introduction}
The growing global population and rapid urbanization have increased the demand for efficient vertical transportation in multi-story buildings \cite{Ahlfeldt2022, UNDESA2024, UNDESA2025}. Vertical circulation relies on stairs, escalators, and elevators, but in high-rises, elevators are indispensable for rapid movement between floors \cite{AlKodmany2015, AlKodmany2023}. At the same time, elevators require dedicated shaft space, sometimes occupying 16–32\% of the floor area as part of the service core \cite{Ilgin2023}. Thus, considerable effort has been devoted to improving elevator performance and transport capacity. For example, because a single car per shaft cannot provide sufficient capacity in tall buildings, various operating schemes have been developed. These include zoning, in which floors are partitioned into service zones \cite{AlKodmany2015, AlKodmany2023, Deng2023, Siikonen2024}, sky lobbies where express elevators connect to transfer floors \cite{AlKodmany2015, AlKodmany2023}, multi-car-per-shaft technologies such as double-deck elevators and circulating multi-car systems \cite{Siikonen2024, Sorsa2003, Yu2007, Yu2007b, Zhou2007, Zhou2008, Hirasawa2008, Cortes2021}, destination-control assignment \cite{Ruokokoski2016}, and predictive group-dispatch algorithms for coordinating multiple elevators \cite{Wan2024}. 

Ordinary elevator systems operate on demand. Passengers request service by pressing hall and cabin buttons, and elevator cars are dispatched in response to these requests. In contrast, a Shabbat elevator operates according to a fixed schedule rather than passenger requests. To comply with religious restrictions on directly operating electrical devices during the Shabbat, it repeatedly serves a predetermined sequence of floors, stopping automatically at each designated floor. Passengers board and leave the elevator without interacting with the control system \cite{Pilzer2015}.

Ordinary and Shabbat elevators correspond to two distinct classes of driven transport processes. Ordinary elevators respond to stochastic passenger arrivals through demand-dependent control, whereas Shabbat elevators follow deterministic periodic motion independent of passenger demand. Ordinary elevators are known to exhibit synchronization~\cite{Poschel1994,Hikihara1997,Feng2021,Tanida2021,Tanida2022,Tanida2026,Tarama2026}. This raises the question of whether and how synchronization emerges when two distinct types of oscillators coexist. The two operating modes are coupled through the shared population of waiting passengers: when one elevator picks up passengers, fewer remain waiting for the other. More broadly, this question concerns how interactions give rise to collective dynamics and affect transport performance~\cite{Nagatani2002a,Helbing2001,Chowdhury2000b}. The aim of this work is to understand the resulting synchronization and its consequences for transport performance.

\section{System description}
\subsection{Setup}
Our elevator system consists of two cars: a Shabbat elevator that stops at every floor, $x\in \{0, 1,\ldots,K\}$, and an on-demand elevator that serves requested floors. The dynamics operates in discrete time steps. The number of passengers waiting at the floors at a given time, $n(x,t)$, changes due to the elevator dynamics, described in \cref{sec:elevator-dynamics}, and due to the inflow of passengers, described as a Poisson process in \cref{sec:passenger-dynamics}. 

We consider two passenger flow scenarios: a downward flow, where passengers flow in at all upper floors $x\ne 0$ to the ground floor, and an upward flow, where passengers arrive at the ground floor to go up. The corresponding modes of elevator operation are summarized in \cref{tab:scenario}.

While our setup is intentionally simple, it retains essential features of the system and is sufficient to exhibit complex collective behavior.

\begin{table}[ttbp]
    \centering
    \begin{tabular}{p{0.16\columnwidth}|p{0.41\columnwidth}|p{0.41\columnwidth}|}
    elevator type & on-demand & Shabbat \\
         &  \includegraphics[width=3cm,bb=70 130 180 200,clip,]{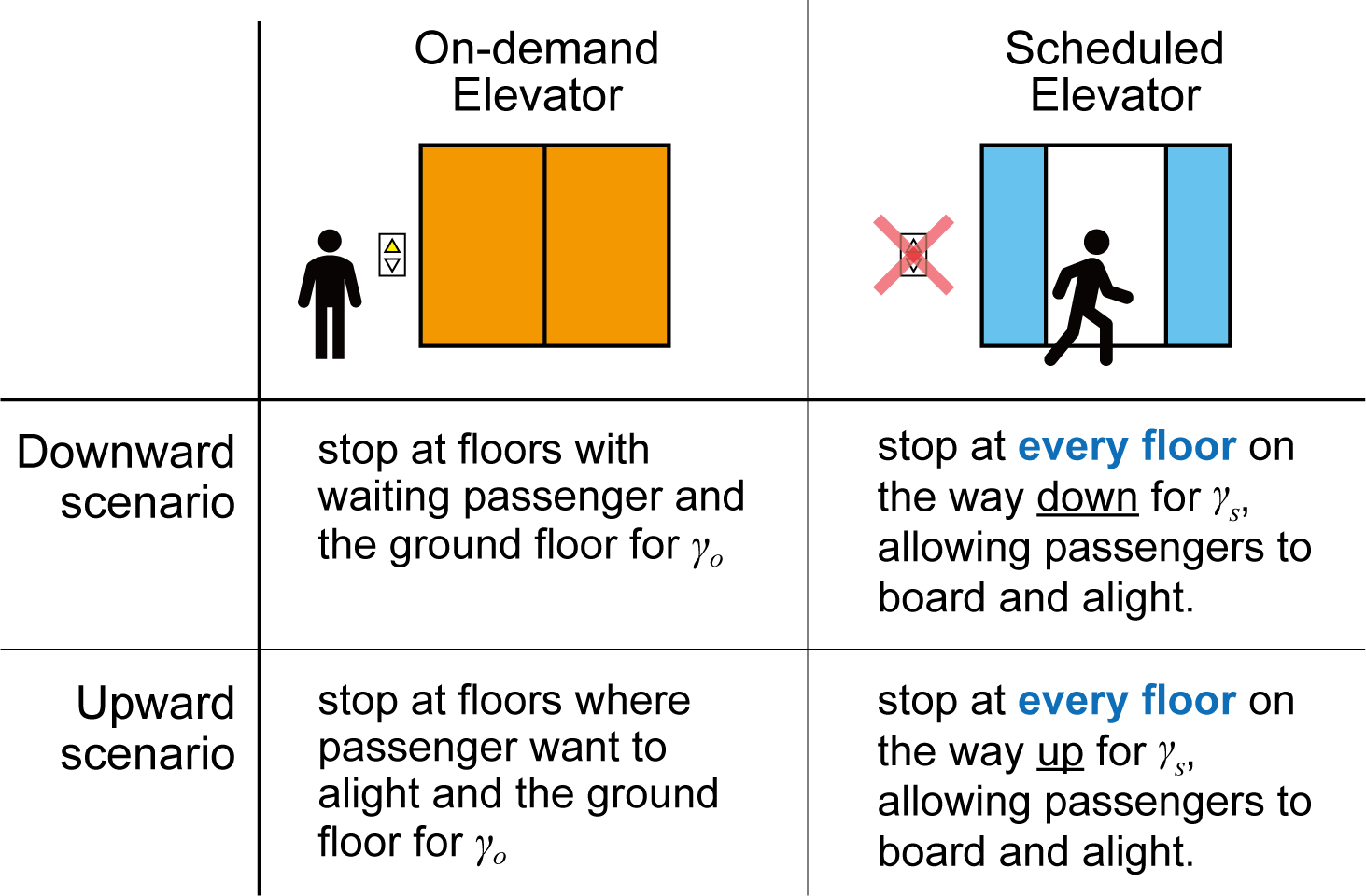} &
         \includegraphics[width=3cm,bb=215 130 325 200,clip,]{fig_ProblemFormulation.png} \\ \hline\hline
       downward scenario  & 
       stops at floors where passengers wait, $n(x,t)\ne 0$ and at the ground floor $x=0$ for $\tau_o$ time steps &
       stops at each floor for $\tau_s$ time steps on the way down\\ \hline
       upward scenario &
       stops at floors where passengers want to exit and at the ground floor for $\tau_o$ time steps&
       stops at each floor for $\tau_s$ time steps on the way up\\ \hline
    \end{tabular}
    \caption{System setup and modes of elevator operation}
    \label{tab:scenario}
\end{table}

\subsection{Passenger inflow and transport}
\label{sec:passenger-dynamics}
For simplicity, we do not distinguish passengers according to their religious observance or preferences for elevator types. We assume that all passengers can press the call button and board whichever elevator arrives first. Let $A(x,t)$ denote the number of passengers added to the queue on floor $x$ at the end of step $t$. These passengers receive arrival-time label $t$ and first become eligible to board in step $t+1$. All recorded times are discrete processing-step labels.

For each passenger $p$, we record the arrival time at the elevator lobby on the origin floor, $t_p^{\mathrm{arr}}$; the boarding time, $t_p^{\mathrm{board}}$; the alighting time at the destination floor, $t_p^{\mathrm{alight}}$; and the identity of the elevator used. The rules governing boarding and alighting are specified below.
 
\subsubsection{Downward scenario}
In the \textit{downward scenario}, passengers arrive at the elevator lobby on each floor $x=1,\ldots,K$ to travel to the ground floor. Arrivals follow independent Poisson processes with rate $\mu/K$ on each floor, where $\mu$ is the total inflow rate across all $K$ floors. At each time step,
\begin{equation}
A(x,t) \sim \operatorname{Poisson}\left(\frac{\mu}{K}\right),
\qquad x=1,\ldots,K.
\end{equation}

Let $n(x,t)$ denote the number of passengers waiting on floor $x$ at the beginning of step $t$. With unlimited capacity, all waiting passengers board whenever eligible boarding is processed at their floor under the rules below. Boarding precedes new arrivals, giving
\begin{equation}
n(x,t+1)=
\begin{cases}
A(x,t) &
\begin{aligned}[t]
&\text{if eligible boarding is}\\
&\text{processed at floor }x,
\end{aligned}\\[2pt]
n(x,t)+A(x,t) & \text{otherwise}.
\end{cases}
\end{equation}
At the ground floor, all passengers exit the elevator, and no passengers join a queue. Thus,
\begin{equation}
n(0,t+1)=0.
\end{equation}

\subsubsection{Upward scenario}
In the \textit{upward scenario}, passengers arrive at the elevator lobby on the ground floor according to a Poisson process with rate $\mu$. At each time step,
\begin{equation}
    A(0,t) \sim \operatorname{Poisson}(\mu).
\end{equation}
Each passenger's destination floor is chosen independently and uniformly at random from $\{1,\ldots,K\}$. Under the same assumptions of unlimited elevator capacity and boarding before new arrivals are added, the update rule is
\begin{equation}
    n(0,t+1)=
    \begin{cases}
    A(0,t) &
    \begin{aligned}[t]
    &\text{if boarding is processed}\\
    &\text{at the ground floor},
    \end{aligned}\\[2pt]
    n(0,t)+A(0,t) & \text{otherwise}.
    \end{cases}
\end{equation}
At each upper floor, passengers whose destination is that floor exit the elevator, and no passengers join a queue. Thus,
\begin{equation}
    n(x,t+1) = 0,
    \qquad x=1,\ldots,K.
\end{equation}


    
\subsection{Elevator dynamics}
\label{sec:elevator-dynamics}
\subsubsection{Common rules}
We consider one Shabbat elevator and one on-demand elevator, indexed by $i=s$ and $i=o$, respectively. Each elevator travels between the ground floor $0$ and the top floor $K$. Let $x_i(t)$, $v_i(t)$, and $\Delta_i(t)$ denote the position, retained direction, and remaining dwell time of elevator $i$ at the beginning of step $t$. We distinguish $v_i(t)$ from $\widehat v_i(t)$, the direction selected for the current step. Both retained and selected directions take values in $\{-1,1\}$ for the Shabbat elevator and $\{-1,0,1\}$ for the on-demand elevator, where $+1$, $-1$, and $0$ indicate upward travel, downward travel, and no movement, respectively. We describe the fixed-dwell-time setting, in which $\tau_s$ and $\tau_o$ are positive integers and dwell-time variability is zero.

Each step proceeds in the following order: request allocation (Down only), direction selection, the on-demand elevator update, the Shabbat elevator update, and new passenger arrivals. Passenger lists are updated immediately, so the Shabbat elevator serves the queue remaining after the on-demand elevator has boarded all eligible passengers. In the Down case, allocation guides routing but does not reserve passengers: either elevator may board eligible passengers at a floor allocated to the other.

Directions are selected even during dwell periods. For the Shabbat elevator, $\widehat v_s(t)=v_s(t)$; the on-demand selection rules are given below. The selected on-demand direction is retained for the next step, so $v_o(t+1)=\widehat v_o(t)$. Positions evolve as
\begin{equation}
x_i(t+1)=x_i(t)+\widehat v_i(t)s_i(t),\qquad
s_i(t)=
\begin{cases}
0 & \Delta_i(t)>0,\\
1 & \Delta_i(t)=0.
\end{cases}
\end{equation}
If $\Delta_i(t)>0$, the dwell timer decreases by one and no passenger exchange occurs. Otherwise, passengers alight and then board at $x_i(t+1)$, even if $\widehat v_i(t)=0$.

Passengers alight at their destinations. At intermediate floors, waiting passengers board if their desired direction matches $\widehat v_i(t)$, with either direction accepted when $\widehat v_i(t)=0$. At terminals, passengers board only in the direction toward the building interior. Capacity is unlimited, and all eligible passengers board. Boarding, alighting, and subsequent arrivals in step $t$ are timestamped $t$; new arrivals can board from step $t+1$ onward.

We introduce a binary variable $C_i(t)\in\{0,1\}$ that indicates whether the condition for starting a new dwell period is satisfied. The dwell timer evolves as
\begin{equation}
\Delta_i(t+1)=
\begin{cases}
\Delta_i(t)-1 & \Delta_i(t)>0,\\
\tau_i & \Delta_i(t)=0\text{ and }C_i(t)=1,\\
0 & \text{otherwise}.
\end{cases}
\label{eq:timer_general}
\end{equation}
When a new dwell period is imposed, the processing step is followed by $\tau_i$ steps without movement or passenger exchange. Passengers arriving during a dwell period may board afterward if the elevator is still at their floor when boarding is next processed; departure and return are not required.

\subsubsection{Shabbat elevator}

The Shabbat elevator follows a fixed route independent of passenger requests. Its stored direction is updated at the terminals:
\begin{equation}
    v_s(t+1)=\begin{cases}
        +1 & x_s(t+1)=0,\\
        -1 & x_s(t+1)=K,\\
        v_s(t) & \text{otherwise}.
    \end{cases}
\end{equation}
The dwell condition uses the direction before this reversal:
\begin{equation}
    C_s(t)=\begin{cases}
    \widehat v_s(t)=-1\ \text{or}\ x_s(t+1)=K
    & \text{downward scenario},\\
    \widehat v_s(t)=+1\ \text{or}\ x_s(t+1)=0
    & \text{upward scenario}.
\end{cases}
\end{equation}
Thus, the elevator dwells at every floor on the passenger-carrying leg of its route and at both terminals, but has no intermediate dwell periods on the return leg. These dwell periods occur regardless of whether passengers board or alight. Downward-bound passengers board at upper floors and alight at the ground floor; upward-bound passengers board at the ground floor and alight at their assigned destinations.

\subsubsection{On-demand elevator}
In the downward scenario, requests are reassigned at each step to all elevators minimizing the estimated service time for each floor with waiting passengers, including ties. Estimates use the state before direction selection and, for the on-demand elevator, the highest floor allocated in the preceding step. Appendix~\ref{app:request-allocation} gives the estimation formulas and allocation procedure.

If the on-demand elevator carries passengers, it selects $\widehat v_o(t)=-1$. If it is empty and $v_o(t)=-1$, it continues to descend until it reaches the ground floor, where it selects $\widehat v_o(t)=0$ at the next step. If the elevator is empty and $v_o(t)\geq0$, it prioritizes allocated requests above its current floor, followed by those at its current floor and then those below. The corresponding selected directions are $+1$, $0$, and $-1$, respectively. If no requests are allocated, it selects $\widehat v_o(t)=0$. At an intermediate floor reached during ascent, downward-bound passengers can board only in a subsequent step after direction reselection.

In the upward scenario, direction selection depends only on the elevator's position and occupancy. Let $H_o(t)$ indicate whether the elevator carries passengers at the beginning of step $t$, taking the value $1$ if occupied and $0$ otherwise. The selected direction is
\begin{equation}
    \widehat v_o(t)=
    \begin{cases}
    +1 & H_o(t)=1,\\
    -1 & H_o(t)=0\text{ and }x_o(t)>0,\\
    0 & \text{otherwise}.
    \end{cases}
\end{equation}
The elevator carries passengers upward and returns to the ground floor when empty, where it waits for passengers. Boarding affects direction selection in the following step; movement remains subject to the dwell timer.

Let $B_o(t)$ and $L_o(t)$ denote the numbers of passengers boarding and alighting from the on-demand elevator in step $t$, respectively. In both scenarios, the dwell condition is given by
\begin{equation}
C_o(t)=
\begin{cases}
1 & B_o(t)+L_o(t)>0
    \text{ or }x_o(t+1)\in\{0,K\},\\
0 & \text{otherwise}.
\end{cases}
\end{equation}
Whenever $\Delta_o(t)=0$, a dwell period of $\tau_o$ starts if passengers board or alight, or if the elevator is at either terminal after movement, including zero displacement. An elevator remaining idle at the ground floor therefore checks for boarding every $\tau_o+1$ steps. Direction selection continues during dwell periods and may cause the elevator to leave before the next boarding check in the downward scenario.

\subsection{Synchronization and transport performance}
\label{sec:synchronization-performance}

Each condition $(\mu,\tau_s)$ is simulated for $100$ independent runs of $10^5$ time steps, with randomized initial elevator states and passenger arrivals.
Elevator positions are recorded at every time step, and the first $1000$ steps of each run are discarded; the measures below are computed from the remaining $9.9\times10^4$ steps.

A departure is defined as a transition from floor $0$ to floor $1$. Let $\tau_n$ ($n=1,\ldots,N$) denote the intervals between consecutive departures in the merged departure sequence of both elevators, with simultaneous departures giving $\tau_n=0$. We define a Kuramoto-type order parameter~\cite{Kuramoto1984,Tanida2021},
\begin{equation}
    S=\left|\frac{1}{N}\sum_{n=1}^{N}
    \exp\left(\frac{2\pi\mathrm{i}\tau_n}{T_{\mathrm{ref}}}\right)\right|,
    \label{eq:op}
\end{equation}
and average it over independent runs. The reference period is $T_{\mathrm{ref}}=\bar{\ell}+g$, where $\bar{\ell}$ is the mean excursion duration (from the first record at floor $1$ to the next return to floor $0$) pooled over both elevators within each run, and $g=10$ is a fixed offset accounting for the ground-floor dwell. The order parameter measures the concentration of departure intervals modulo $T_{\mathrm{ref}}$, rather than the phase difference between the elevators; regular departures by a single elevator also yield $S=1$.

To resolve temporal changes in synchronization, we also compute a windowed order parameter $S_\mathrm{w}$: the remaining time series of each run is divided into non-overlapping windows of $2000$ time steps, and Eq.~\eqref{eq:op} is evaluated within each window, with $\tau_n$ and $T_{\mathrm{ref}}$ obtained from that window alone.
Since one round trip of the Shabbat elevator takes $T_s \lesssim 130$ time steps ($\tau_s \le 10$), each window contains about $20$ round trips, long enough to average over individual cycles, yet short enough to capture switching between synchronized and desynchronized states.
We report the mean and standard deviation of $S_\mathrm{w}$ over all windows of all runs ($49$ windows per run).

We also report the cycle-time ratio $T_s/T_o$, where $T_i$ is the mean interval between consecutive departures of elevator $i$ in the coupled two-elevator simulations. This interval includes travel, dwell periods, and any additional waiting at the ground floor. Complete departure-to-departure intervals within the observation window are pooled across runs for each elevator, and $T_s/T_o$ is the ratio of these pooled means.

Transport statistics include passengers who alight after the first $1000$ steps and before the end of each run. For passenger $p$, the waiting and in-car times, measured in time steps, are
\begin{equation}
    w_p=t_p^{\mathrm{board}}-t_p^{\mathrm{arr}},
    \qquad
    r_p=t_p^{\mathrm{alight}}-t_p^{\mathrm{board}}.
\end{equation}
Let $\mathcal P$ be the set of completed passenger records pooled across runs at the same parameter setting, and let $M=|\mathcal P|$. The mean times, irrespective of the elevator used, are
\begin{equation}
    T_{\mathrm{wait}}=\frac{1}{M}\sum_{p\in\mathcal P}w_p,
    \qquad
    T_{\mathrm{in}}=\frac{1}{M}\sum_{p\in\mathcal P}r_p.
\end{equation}
The mean total journey time is $T_{\mathrm{total}}=T_{\mathrm{wait}}+T_{\mathrm{in}}$.

Passengers still waiting or onboard at the end of a run are excluded. If $M_i$ denotes the number of completed passengers transported by elevator $i$, the fraction transported by that elevator is
\begin{equation}
    R_i=\frac{M_i}{M_s+M_o},\qquad i\in\{s,o\}.
\end{equation}
Pooling gives each completed passenger equal weight. The mean times and fractions $R_i$ are undefined when $M=0$.

\section{Results}
\subsection{Downward scenario}
\subsubsection{Simulation results}
Two parameters are varied in the analysis: the dwell time of the Shabbat elevator, $\tau_s$, and the inflow rate, $\mu$, while the number of floors, $K = 10$, and the stopping duration of the on-demand elevator, $\tau_o = 10$, are kept constant.


\begin{figure}[h]
\centering
\includegraphics[width=0.99\linewidth]{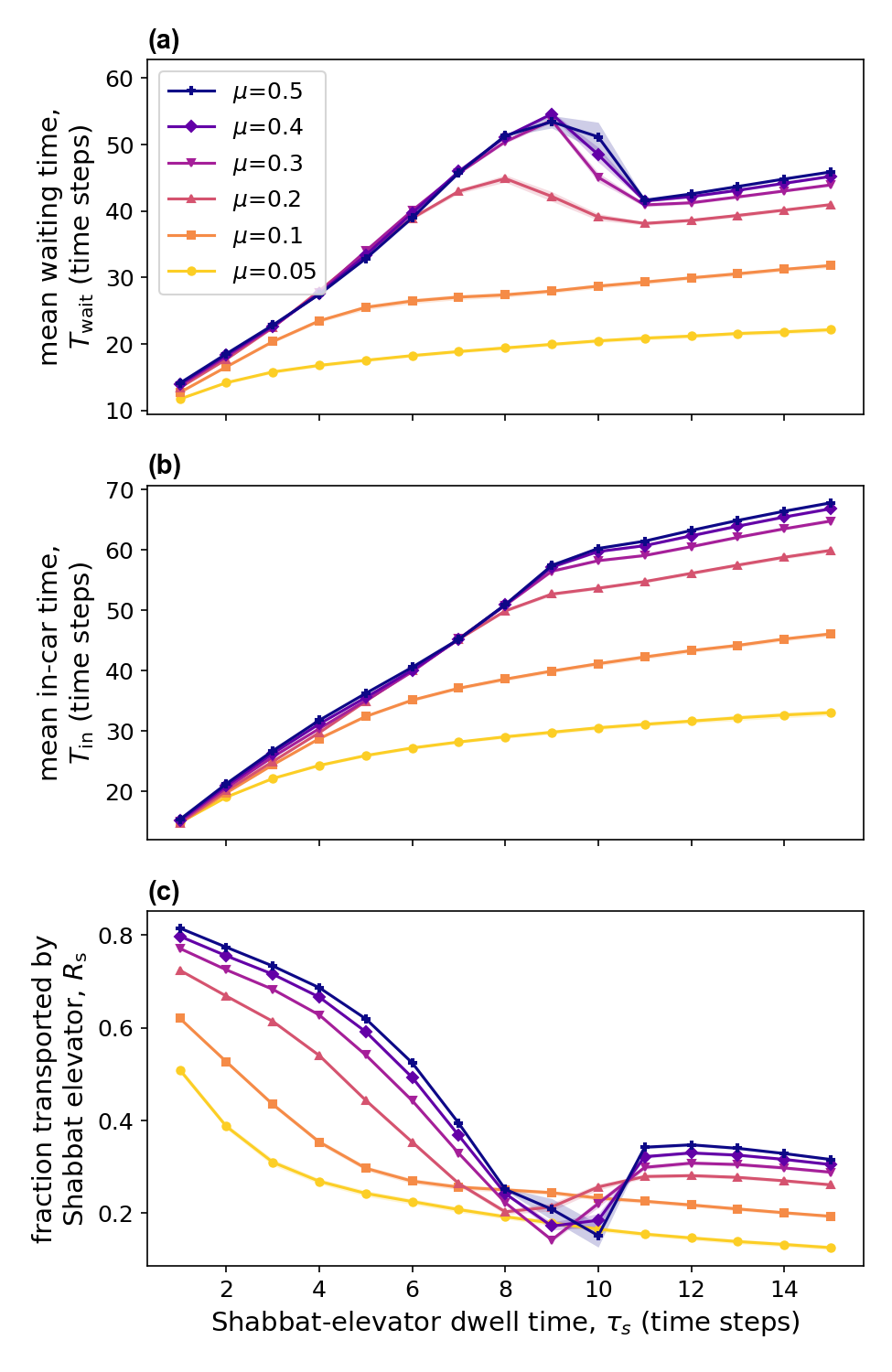}
\caption{Performance metrics; (a) mean passenger waiting time on their initial floor, $T_\text{wait}$, (b) mean in-car time $T_\text{in}$, and (c) fraction transported by Shabbat elevator, $R_s$. Shaded regions indicate the standard deviation across 100 independent simulation runs.}
\label{fig:indexDown}
\end{figure}


$T_\text{in}$ increases monotonically as $\tau_s$ increases (\cref{fig:indexDown}b).
Counterintuitively, $T_\text{wait}$ does not increase monotonically at $\mu\geq0.2$ (\cref{fig:indexDown}a). Rather than increasing monotonically, $T_\text{wait}$ rises steeply with $\tau_s$, reaches a pronounced peak, and then declines sharply (\cref{fig:indexDown}a). Over the same range of $\tau_s$, $R_\text{s}$ first decreases and subsequently increases (\cref{fig:indexDown}c). Beyond this minimum, the recovery of the Shabbat elevator's transport share accompanies the decrease in mean waiting time.

\begin{figure}[ht]
\centering
\includegraphics[width=0.99\linewidth]{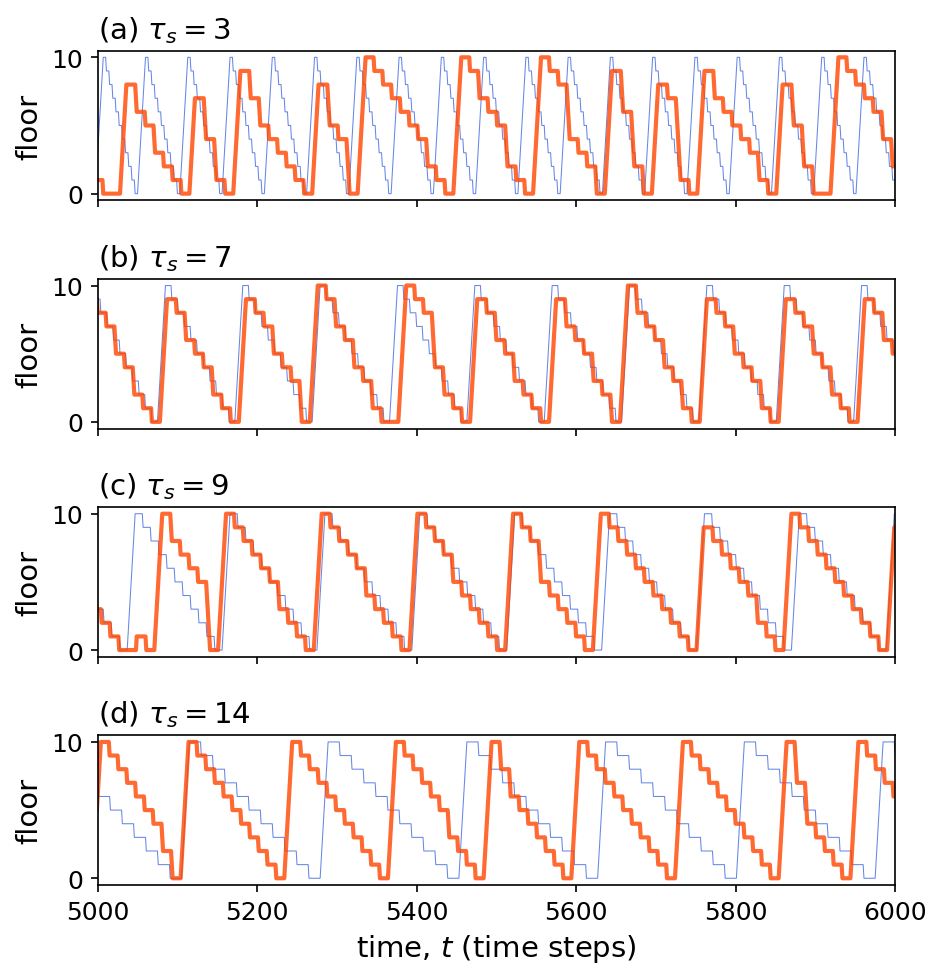}
\caption{Time evolution of elevator positions in the downward scenario for $\mu = 0.5$, $\tau_o = 10$ and $K = 10$. The orange thick line represents the on-demand elevator, while the blue thin line denotes the Shabbat elevator.}
\label{fig:exampleDown}
\end{figure}

At $\mu=0.5$, the two elevators are not synchronized for $\tau_s = 3$ (\cref{fig:exampleDown}a). The two elevators exhibit synchronized motion at $\tau_s=7$ and $9$ (\cref{fig:exampleDown}b,c), whereas synchronization is lost again for $\tau_s = 14$ (\cref{fig:exampleDown}d).

\begin{figure}[ht]
\centering
\includegraphics[width=\columnwidth]{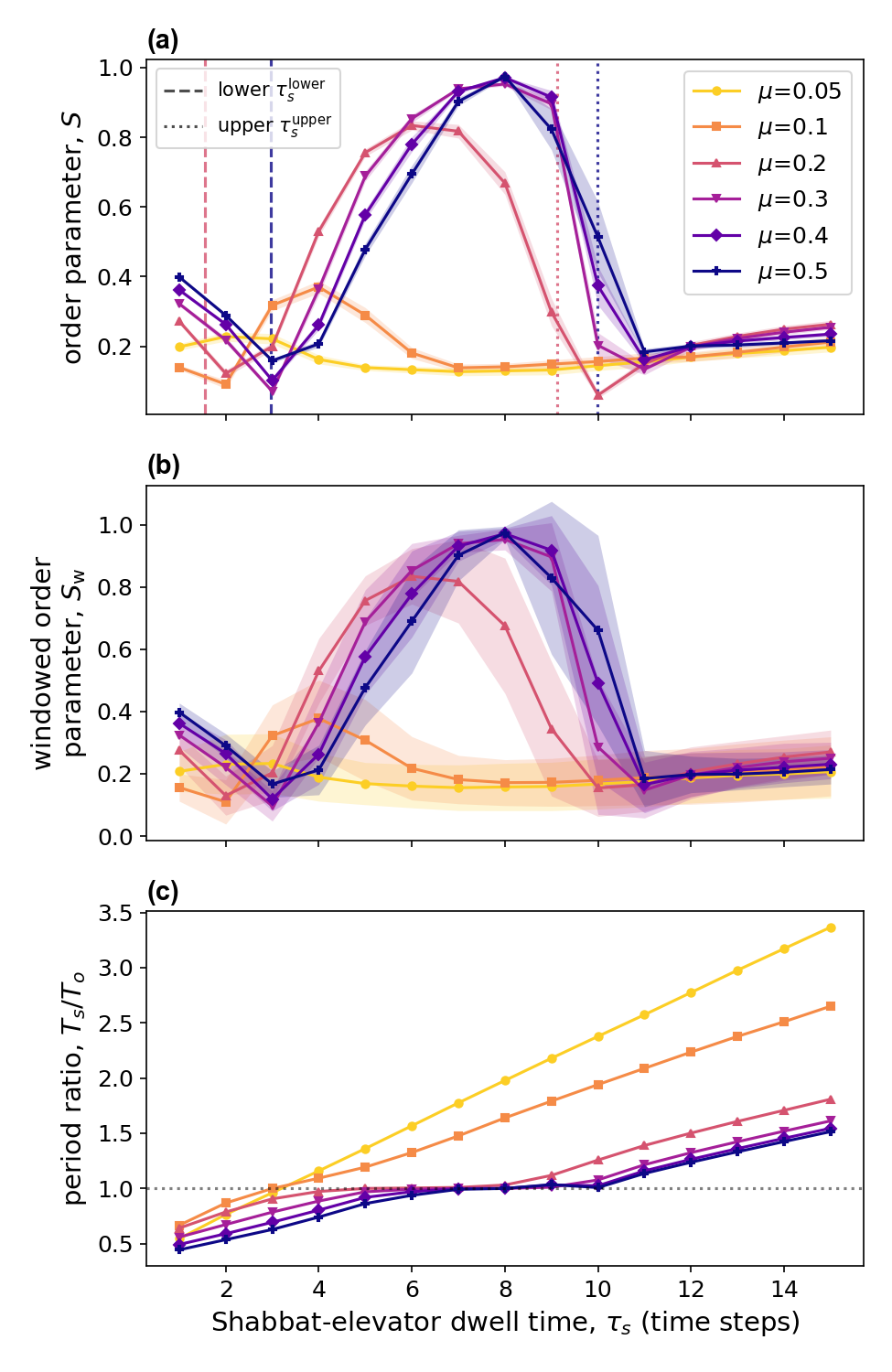}
\caption{Synchronization measures in the downward scenario as functions of the Shabbat elevator dwell time $\tau_s$ for various passenger arrival rates $\mu$, with $\tau_o=10$ and $K=10$. (a) Order parameter $S$. Dashed lines indicate the estimated lower and upper boundaries of the synchronized regime, with colors identifying $\mu$ as in the legend. (b) Departure-to-departure cycle-time ratio $T_s/T_o$. Shaded regions in (a) indicate the standard deviation across 100 independent simulation runs.}
\label{fig:OrderDown}
\end{figure}

We quantify the synchronization between the two elevators using the order parameter $S$ defined in \cref{sec:synchronization-performance}. Within the range studied, the order parameter for $\mu \geq 0.2$ increases strongly at intermediate values of $\tau_s$ and decreases again at larger $\tau_s$ (\cref{fig:OrderDown}a). For lower arrival rates, this maximum is much weaker or absent.

The Shabbat elevator's cycle time increases linearly with its dwell time, $T_s=2K+(K+1)\tau_s$. Nevertheless, for $0.2\le\mu\le0.5$, the ratio $T_s/T_o$ remains approximately unity over the parameter range where $S>0.6$ (\cref{fig:OrderDown}). Together with the trajectory observations, this agreement supports the interpretation of synchronized motion in this range.

Under some conditions, increasing $\tau_s$ induces desynchronization and reduces passenger waiting time. At $\mu=0.5$, increasing $\tau_s$ from $9$ to $11$ reduces the order parameter from $0.82$ to $0.18$. The mean waiting time decreases from $53.4$ to $41.6$, while the mean in-car time increases from $57.4$ to $61.5$. Calculated from the unrounded means, these changes are a decrease of $11.8$ and an increase of $4.0$ time steps, respectively, giving a net reduction of $7.8$ time steps in the mean total journey time.

\subsubsection{Mathematical estimation of the synchronized regime}
As shown in \cref{fig:indexDown}, waiting time decreases when $\tau_s$ exceeds the upper boundary of the high-$S$ region. Within this region, the elevators are observed to remain close as the trailing elevator catches up. We estimate the boundaries from this catch-up condition: for the Shabbat elevator at the upper boundary and the on-demand elevator at the lower boundary.

\begin{figure}[ht]
\centering
\includegraphics[width=0.99\linewidth]{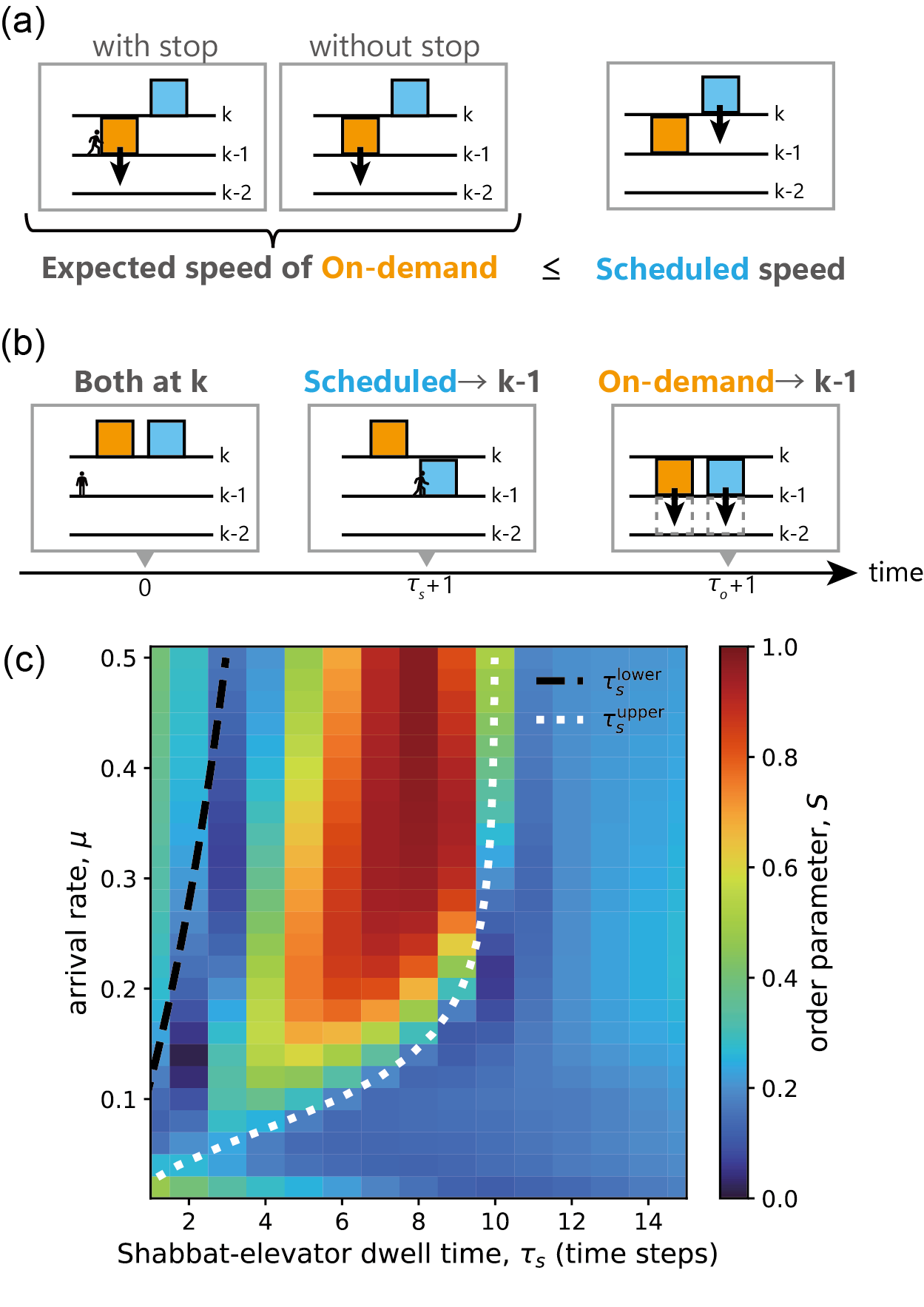}
\caption{(a) Upper bound: condition in which the Shabbat elevator moves faster than the effective speed of the on-demand elevator, accounting for stopping and non-stopping events. (b) Lower bound: condition under which the on-demand elevator catches up with the Shabbat elevator. (c) Order parameter $S$, with the estimated upper and lower boundaries from \cref{eq:upper_bound,eq:lower_bound} shown by white and black dashed lines, respectively. }
\label{fig:PhaseDiagramDown}
\end{figure}

\textit{a) Upper bound.}
Near the upper boundary, we assume that the on-demand elevator leads and serves almost all passengers (\cref{fig:PhaseDiagramDown}a and \cref{fig:indexDown}c), so its mean cycle time $T_o^\ast$ can be estimated independently of the Shabbat elevator. Passengers arrive independently at each floor according to a Poisson process with rate $\mu/K$. Approximating each floor's service interval by the mean cycle time $T_o^\ast$, we estimate the probability of at least one arrival as
\begin{equation}
    p^\ast=1-\exp\left(-\frac{\mu T_o^\ast}{K}\right).
\end{equation}
The expected number of passenger-induced stops at upper floors is then approximated by $Kp^\ast$.

Adding the travel time $2K$, the expected dwell time $K\tau_o p^\ast$ at upper floors, and the ground-floor dwell $\tau_o$ gives
\begin{equation}
    T_o^\ast=2K+K\tau_o p^\ast+\tau_o.
    \label{eq:T_o}
\end{equation}
This approximation assumes a full-height round trip and neglects additional delays due to direction reselection, idle waiting, and mandatory top-floor dwell when no passenger-induced stop occurs there.

The estimated downward duration and effective speed are
\begin{equation}
    T_{\mathrm{down}}^\ast=K+K\tau_o p^\ast,
    \qquad
    u_o^\ast=\frac{K}{T_{\mathrm{down}}^\ast}
    =\frac{1}{1+\tau_o p^\ast}.
\end{equation}

For the Shabbat elevator, which stops at every floor during descent, the effective downward speed is
\begin{equation}
    u_s=\frac{1}{1+\tau_s}.
    \label{eq:v_s}
\end{equation}

Within this approximation, the trailing Shabbat elevator closes the gap when $u_s>u_o^\ast$. Equating the speeds gives the estimated upper boundary:
\begin{equation}
    \tau_s^{\mathrm{upper}}
    =\tau_o p^\ast
    =\tau_o\left[1-\exp\left(-\frac{\mu T_o^\ast}{K}\right)\right].
    \label{eq:upper_bound}
\end{equation}

We numerically solve the self-consistent equation~\eqref{eq:T_o} for $T_o^\ast$ and substitute the result into \cref{eq:upper_bound}. The resulting curve (white dashed line in \cref{fig:PhaseDiagramDown}c) agrees well with the upper edge of the $S>0.4$ region for $\mu>0.025$.

\textit{b) Lower bound.}
We estimate the lower boundary of $\tau_s$ for synchronized motion using a local, mean catch-up condition. Specifically, we compare the expected time required by each elevator to descend one floor after arriving at an intermediate floor. This provides an approximate criterion for reducing the separation between the elevators, rather than a rigorous condition for sustained synchronization.

Let $\delta>0$ denote the arrival-time lag of the on-demand elevator behind the Shabbat elevator at the intermediate floor. Since the Shabbat elevator removes all waiting passengers upon arrival, the probability that no new passengers arrive before the on-demand elevator reaches that floor is then
\begin{equation}
    p(\delta)=\exp\left(-\frac{\mu\delta}{K}\right).
    \label{eq:prob_p}
\end{equation}
In this case, the on-demand elevator passes the floor without stopping.

If the on-demand elevator stops, the time from its arrival at this floor to its arrival at the next lower floor is
\begin{equation}
    T_{\mathrm{stop}}=\tau_o+1,
\end{equation}
whereas passing without stopping requires only one travel step:
\begin{equation}
    T_{\mathrm{pass}}=1.
\end{equation}
Let $D_o$ denote the on-demand elevator's one-floor traversal time. Its conditional mean is
\begin{equation}
    \mathbb{E}[D_o\mid\delta]
    =(1-p(\delta))(\tau_o+1)+p(\delta)
    =1+(1-p(\delta))\tau_o.
    \label{eq:expected_one_floor_time}
\end{equation}
For the Shabbat elevator, the corresponding time is
\begin{equation}
    D_s=1+\tau_s.
    \label{eq:Shabbat_one_floor_time}
\end{equation}
Within this local approximation, the on-demand elevator reduces its arrival-time lag on average when
$\mathbb{E}[D_o\mid\delta]<D_s$, or equivalently, \begin{equation}
    \tau_s>
    \tau_o\left[1-\exp\left(-\frac{\mu\delta}{K}\right)\right].
    \label{eq:local_catch_up}
\end{equation}

To obtain an estimate in terms of the model parameters, we consider the regime $\tau_s<\tau_o$
\begin{equation}
    \delta\simeq\tau_o-\tau_s.
    \label{eq:representative_lag}
\end{equation}
If both elevators begin dwelling simultaneously at an intermediate floor and then descend to the next floor, their arrival times differ by $\tau_o-\tau_s$. We use this difference as a representative lag, rather than deriving the actual lag distribution.

The resulting estimate of the lower synchronization boundary, $\tau_s^{\mathrm{lower}}$, is defined implicitly by
\begin{equation}
    \tau_s^{\mathrm{lower}}
    =
    \tau_o\left[
    1-\exp\left(
    -\frac{\mu(\tau_o-\tau_s^{\mathrm{lower}})}{K}
    \right)
    \right].
    \label{eq:lower_bound}
\end{equation}
This equation is solved numerically. The estimate describes local mean catch-up under the representative-lag approximation. It does not by itself establish the stability of synchronized motion after the elevators meet.

The black dashed line in \cref{fig:PhaseDiagramDown}c approximately follows the lower edge of the $S>0.1$ region for $\mu>0.14$. Because the upper and lower estimates are compared with different levels of $S$, they should be interpreted as approximate limits of the catch-up regime, rather than boundaries defined by a single threshold in $S$.

\subsection{Upward scenario}
We next consider the upward scenario, in which all passengers board at the ground floor and travel to upper floors. As in the downward scenario, we vary $\tau_s$ and $\mu$ while fixing $K=10$ and $\tau_o=10$.

\begin{figure}[ht]
\centering
\includegraphics[width=0.99\linewidth]{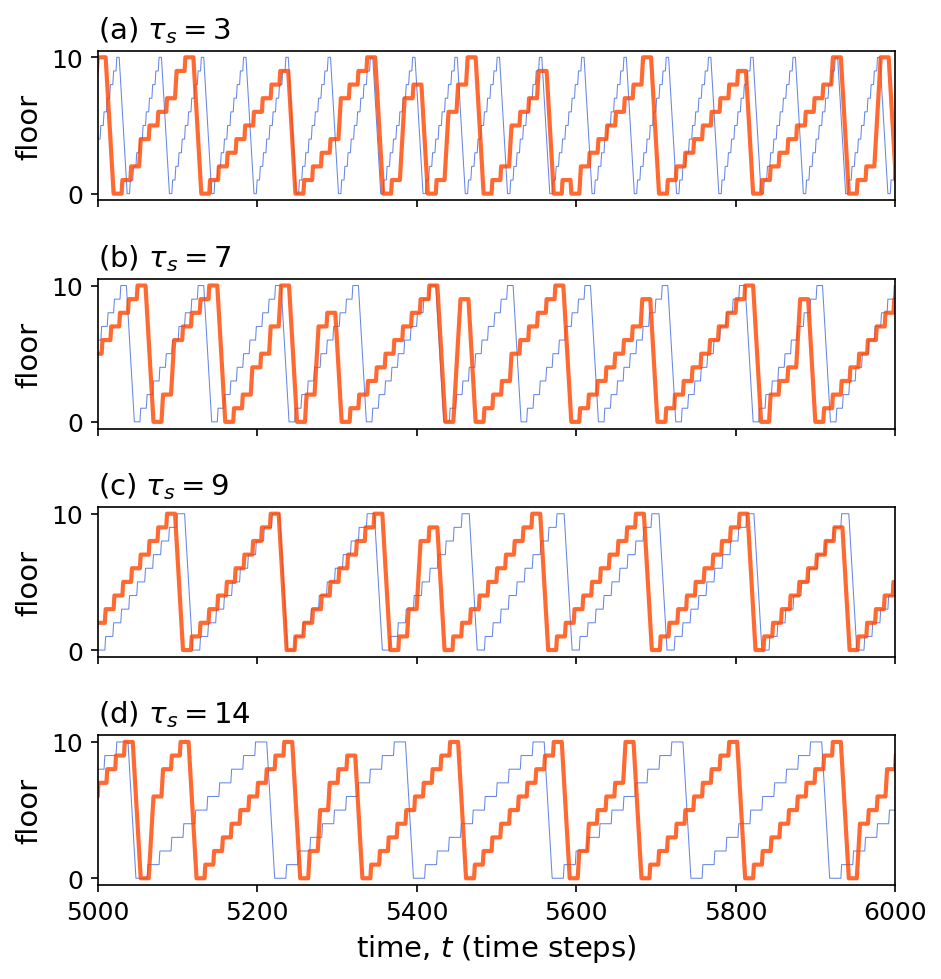}
\caption{Time evolution of elevator positions in the upward scenario for $\mu = 0.5$, $\tau_o = 10$ and $K = 10$. The orange thick line represents the on-demand elevator, while the blue thin line denotes the Shabbat elevator.}
\label{fig:exampleUp}
\end{figure}

Unlike the downward trajectories in \cref{fig:exampleDown}, the upward trajectories at the same parameter values show no clear synchronized motion (\cref{fig:exampleUp}).

\begin{figure}[h]
\centering
\includegraphics[width=0.99\linewidth]{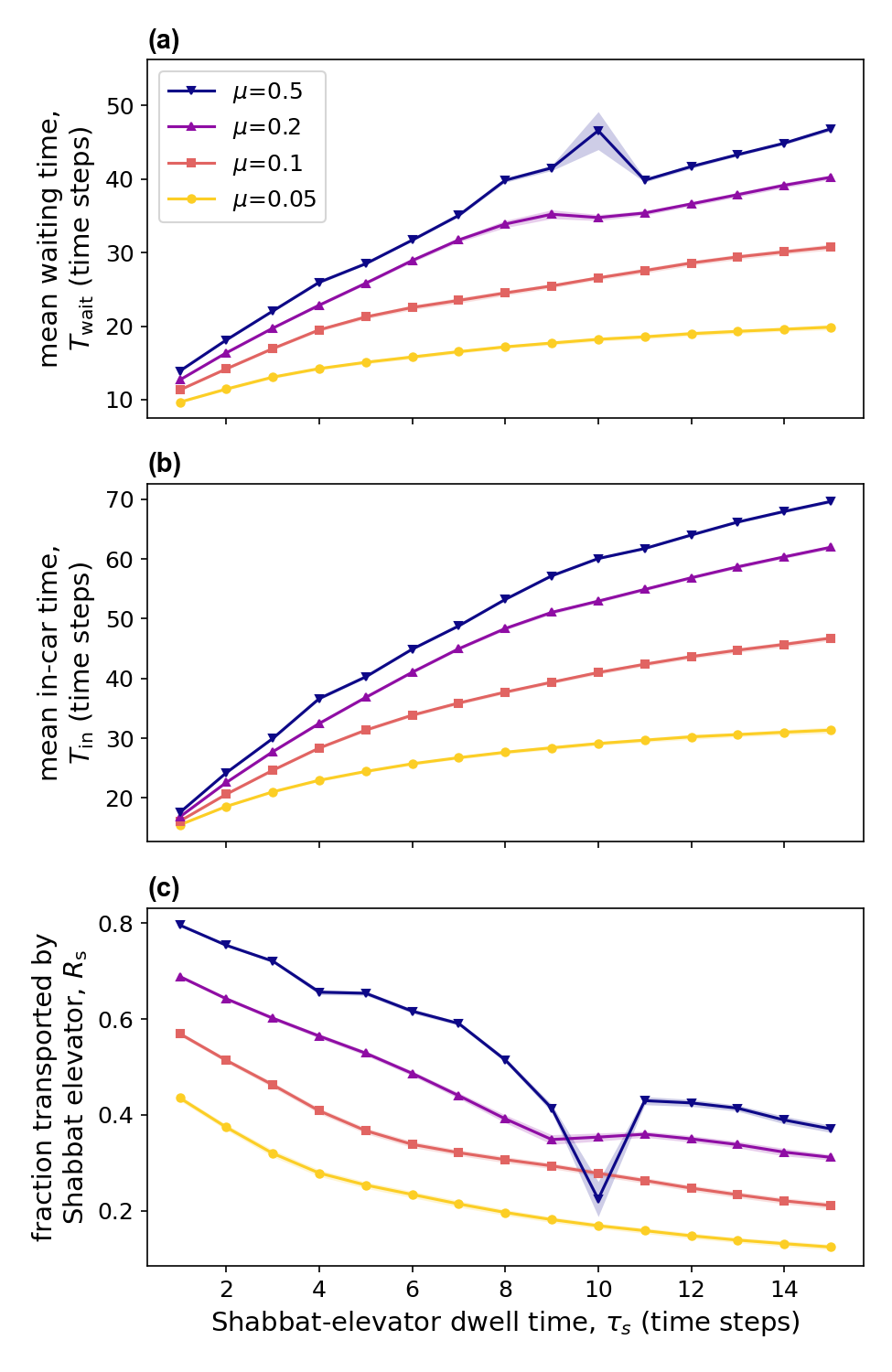}
\caption{Performance metrics; (a) mean passenger waiting time on their initial floor, $T_\text{wait}$, (b) mean in-car time $T_\text{in}$, and (c) fraction transported by Shabbat elevator, $R_s$. Shaded regions indicate the standard deviation across 100 independent simulation runs.}
\label{fig:perfomUp}
\end{figure}

At $\mu=0.5$, the mean waiting time drops as $\tau_s$ increases from $10$ to $11$, whereas the mean in-car time increases monotonically with $\tau_s$ (\cref{fig:perfomUp}b). The Shabbat elevator's transport share decreases sharply around $\tau_s=10$ only at $\mu=0.5$ (\cref{fig:perfomUp}c).

At $\mu=0.5$, increasing $\tau_s$ from $10$ to $11$ reduces the mean waiting time by $6.8$ time steps, from $46.6$ to $39.8$, while increasing the mean in-car time by $1.7$ time steps, from $60.1$ to $61.8$. The mean total journey time, from passenger arrival to alighting, therefore decreases by $5.1$ time steps, from $106.7$ to $101.6$. This local reduction is observed only at $\mu=0.5$.

\begin{figure}[h]
\centering
\includegraphics[width=0.99\linewidth]{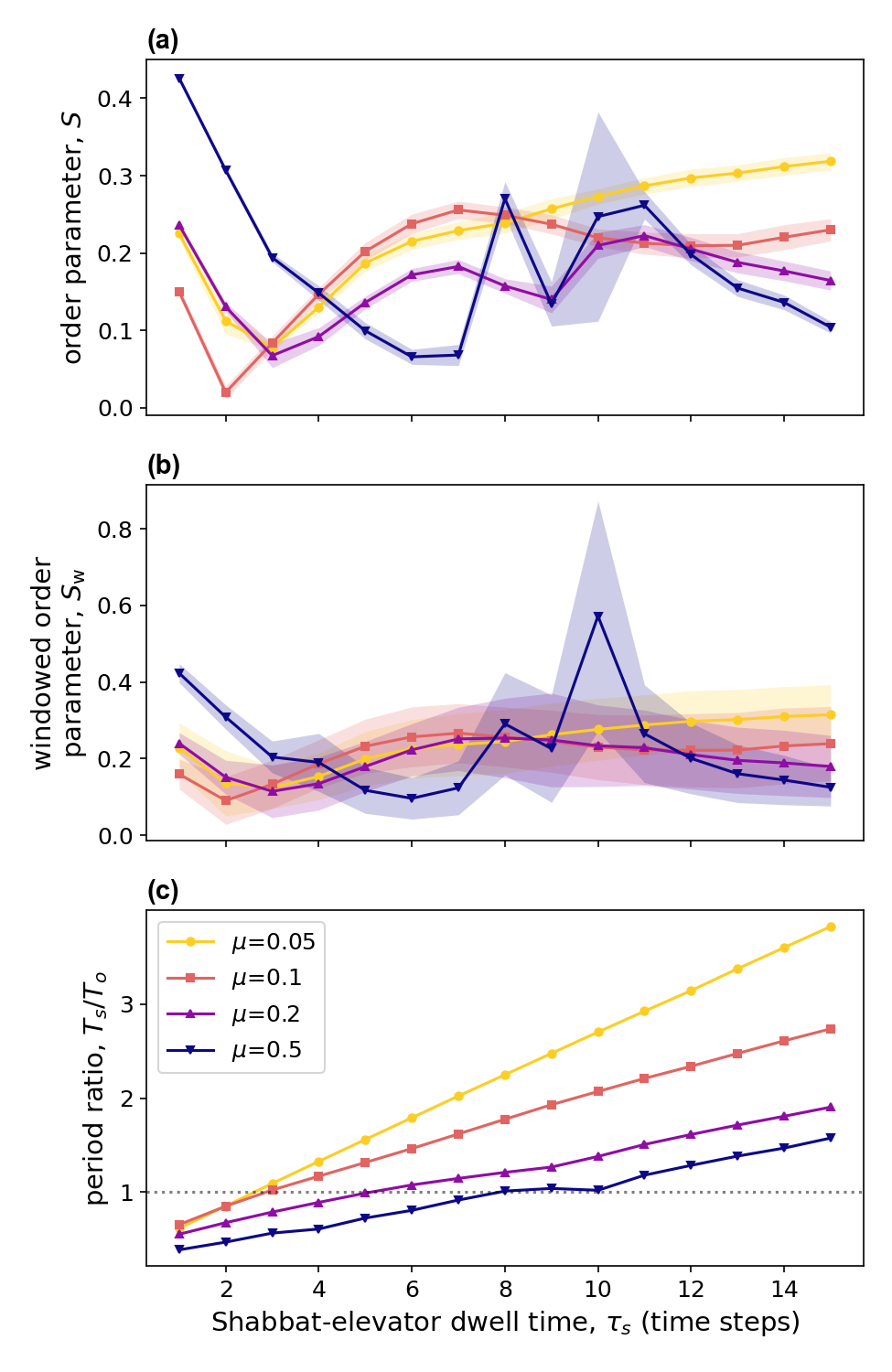}
\caption{
Synchronization measures in the upward scenario as functions of the Shabbat elevator dwell time $\tau_s$ for various passenger arrival rates $\mu$, with $\tau_o=10$ and $K=10$. (a) Order parameter $S$. Dashed and dotted lines indicate the estimated lower and upper boundaries of the synchronized regime, respectively, for $\mu=0.2$ and $0.5$, with colors identifying $\mu$ as in the legend. (b) Windowed order parameter $S_\mathrm{w}$ computed in 2000-step windows. (c) Departure-to-departure cycle-time ratio $T_s/T_o$. Shaded regions indicate the standard deviation across 100 independent simulation runs in (a), and across all windows of all runs ($4900$ windows) in (b).
}
\label{fig:OrderUp}
\end{figure}

Unlike in the downward scenario, the run-averaged order parameter $S$ shows no clear peak (\cref{fig:OrderUp}a). At $\mu=0.5$, its value at $\tau_s=10$ ($S=0.25$) is comparable to those at $\tau_s=9$ and $11$, although the run-to-run variability is markedly greater at $\tau_s=10$.
By contrast, the order parameter $S_{\mathrm w}$, computed over windows of $2000$ time steps, peaks at $\tau_s=10$. At $\mu=0.5$, $29\%$ of the windows at $\tau_s=10$ have $S_{\mathrm w}>0.8$, whereas no windows exceed this threshold at the other tested values of $\tau_s$. These results reveal strong window-to-window variation in departure-interval regularity that is obscured by the run-averaged measure. This behavior occurs near equality of the mean cycle times, $T_s/T_o\simeq1$.

\section{Discussion}

Increasing the Shabbat elevator's dwell time can counterintuitively shorten the mean total journey time: the decrease in waiting time can be greater than the increase in in-car time. This effect is clear in the downward scenario. In the upward scenario, the mean total journey time also decreases when $\tau_s$ increases from $10$ to $11$ at $\mu=0.5$. These results show that a longer dwell time can reduce the mean total journey time in both scenarios, although the reduction in the upward scenario is observed only over a limited parameter range. These findings motivate the hypothesis that a similar benefit may persist under mixed upward and downward demand, which remains to be tested directly.

In the downward scenario, synchronization arises from passenger-mediated coupling. When the Shabbat elevator leads, it collects waiting passengers along its route. The trailing on-demand elevator can then skip stops and catch up with or overtake it. Once the on-demand elevator leads, the Shabbat elevator can close the gap if its effective downward speed is higher. This alternating catch-up mechanism provides an explanation for the observed synchronized motion. Passenger-mediated coupling has also been reported in previous studies~\cite{Poschel1994,Oloan1998,Tanida2021,Nagatani2003,Feng2021}, but the present system is asymmetric. The Shabbat elevator follows a prescribed cycle and acts as a periodic driver, whereas the on-demand elevator responds to the passenger distribution modified by that cycle.

Synchronization can increase waiting time by concentrating the two services into a short interval. Near the upper synchronization boundary, the Shabbat elevator closely follows the on-demand elevator and encounters few waiting passengers, giving a low transport share $R_s$. The system thus behaves approximately as a single-elevator service. Increasing $\tau_s$ beyond this boundary separates the services in time. The Shabbat elevator can then collect passengers arriving after the on-demand elevator has passed, increasing $R_s$ and reducing $T_{\mathrm{wait}}$. A longer dwell time can therefore improve transport performance by reducing the overlap between the two services.

\section{Conclusions}
We showed that increasing the Shabbat elevator's dwell time can reduce the mean total passenger journey time in a system combining Shabbat and on-demand elevators. In the downward scenario, passenger-mediated synchronization concentrates the two services in time and increases passenger waiting time. Increasing the dwell time beyond the synchronization region separates the services, allowing the reduction in waiting time to exceed the increase in in-car time. A reduction in total journey time was also observed over a limited parameter range in the upward scenario.

These findings show that shorter dwell times do not necessarily improve system-wide transport performance: the timing of the two services also matters. Adjusting dwell times may therefore improve performance by reducing service overlap. Whether this benefit persists under mixed upward and downward demand and passenger preferences remains to be tested.

\subsection*{Appendix: Request allocation and service-time estimates}
\label{app:request-allocation}

This algorithm specifies the single-zone configuration with one on-demand elevator and one Shabbat elevator. Its service-time estimates are heuristic inputs to request allocation, rather than exact predictions of future boarding times. All quantities used in an estimate are evaluated before direction selection at the beginning of step $t$.

\paragraph{Downward scenario.}
Let $q_z(t)$ be the number of passengers waiting at floor $z$. Define the travel-time estimate
\begin{equation}
D_t(a,b)=|a-b|+\tau_o\sum_{b<z<a}\mathbf{1}\{q_z(t)>0\}.
\end{equation}
The sum is empty when $a\leq b$. Descending travel includes a dwell penalty for every currently nonempty intermediate queue, irrespective of its allocation; ascending travel has no intermediate dwell penalty. Let
\begin{equation}
h(t)=\max\bigl(\{0\}\cup\mathcal R_o(t-1)\bigr),\qquad h(0)=0,
\end{equation}
where $\mathcal R_o(t-1)$ is the previous step's allocation to the on-demand elevator. Zero is used when this set is empty.

For the on-demand elevator, abbreviate $x=x_o(t)$, $v=v_o(t)$, $\delta=\Delta_o(t)$, and $h=h(t)$. For a target floor $k$, its estimated service time is
\begin{multline}
E_o(k,t)=\\
=\begin{cases}
0 & x=k,\\
\delta+D_t(x,k) & v<0,\ x>k,\\
\delta+D_t(x,0)+D_t(0,k)+\tau_o & v<0,\ x<k,\\
\delta+D_t(x,h)+D_t(h,k)+\tau_o & v>0,\ x>k,\\
\delta+D_t(x,k)+1 & v>0,\ x<k,\ k\geq h,\\
\delta+D_t(x,h)+D_t(h,k)+\tau_o & v>0,\ x<k,\ k<h,\\
\delta+D_t(x,k) & v=0,\ x\ne k.
\end{cases}
\end{multline}
The first case applies even when the dwell timer is positive. The retained direction $v_o(t)$, not the direction about to be selected, is used. The extra step in the fifth case represents the estimator's allowance for boarding after an upward approach; it does not include a possible terminal dwell reset. The implementation initializes a temporary estimate to $10(K+1)N_e\tau_o$, where $N_e=2$, before evaluating the cases; for the allowed directions $-1,0,+1$, one of the listed cases always replaces it.

For the Shabbat elevator, abbreviate $x=x_s(t)$, $v=v_s(t)$, and $\delta=\Delta_s(t)$. Its estimate is
\begin{multline}
E_s(k,t)=\\
=\begin{cases}
0 & v<0,\ x=k,\\
\delta+x-k+(x-k-1)\tau_s & v<0,\ x>k,\\
\delta+x+2K-k+(x+K-k)\tau_s & v<0,\ x<k,\\
\delta+2K-x-k+(K-k)\tau_s & v>0.
\end{cases}
\end{multline}
Allocations are then rebuilt according to
\begin{equation}
\mathcal R_i(t)=\left\{k:q_k(t)>0,\quad E_i(k,t)=\min_{j\in\{s,o\}} E_j(k,t)\right\}.
\end{equation}
Both elevators receive a request in an exact tie. After allocation, the highest allocated floor is saved for use in the next step: $h(t+1)=\max(\{0\}\cup\mathcal R_o(t))$. These assignments affect direction selection but do not reserve passengers exclusively for an elevator.

\paragraph{Upward scenario.}
Service-time estimation and request allocation are skipped in the upward scenario. Direction selection depends only on the elevator's position and onboard passengers, as specified in the main text.

\begin{acknowledgments}
T.P. thanks Professors Isaac Goldhirsch and Baruch Meerson for introducing him to Shabbat elevators and explaining their purpose, religious background, and principles of operation. These discussions sparked our interest in the subject and inspired this study.

S.T. thanks Professor Shigeyuki Komura for fruitful discussions and acknowledges financial support from JSPS KAKENHI (Grant No.~JP25K17790), JST PRESTO (Grant No.~JPMJPR26K6), the JSPS Core-to-Core Program ``Advanced Core-to-Core Network for the Physics of Self-Organizing Active Matter'' (Grant No.~JPJSCCA20230002), the Mitsubishi Foundation, the Odakyu Foundation Research Program, and the Obayashi Foundation Research Program.

M.T. acknowledges financial support from JSPS KAKENHI (Grant No.~JP26K23888) and the JSPS International Joint Research Program (JRPs with DFG, Grant No.~JPJSJRP20261608).

\end{acknowledgments}

\bibliography{shabat-elevator}

\end{document}